# Policy-Gated Verifiable Inference for GraphRAG

AmirAli Hosseini Abrishami
*Faculty of Electrical and Computer Engineering*
*Tarbiat Modares University*
Tehran, Iran
a.hosseiniabrishami@modares.ac.ir

Sadegh Dorri Nogoorani[*]
*Faculty of Electrical and Computer Engineering*
*Tarbiat Modares University*
Tehran, Iran
dorri@modares.ac.ir

***Abstract—*** **Deploying retrieval-augmented generation (RAG) in high-risk, audit-critical environments requires verifiable evidence provenance and immutable state. Standard textual citations provide surface-level attribution but fail to cryptographically bind responses to query-time retrieval state or guarantee temporal integrity. We present a GraphRAG architecture that pairs each served response with a digitally signed Verifiable Inference Receipt. Canonically serialized receipts capture retrieval state (queries, chunk digests, traversed subgraphs) and governance outputs: claim-entity bindings and the ternary decision (allow, qualify, abstain) of Candor, a versioned policy engine whose active version is bound into the receipt. Receipts are committed to an append-only Merkle log, enabling third-party auditors with only the public key to verify log inclusion and message integrity. We evaluated the architecture over 4,080 layer-wise ablation runs per model across six regulatory corpora and two hosted LLMs. The evaluations show that receipt generation incurs minimal performance variance of at most 0.007 relative to baseline graph and policy operations, yet adds verifiability to all responses. A three-judge rescoring and a measured comparison with a signed-citation baseline support these findings.**

## I. Introduction

Retrieval-augmented generation (RAG) grounds large language model (LLM) output in passages fetched from an external source at query time [1], [2]. The retrieved passages are injected into the prompt, and the model is expected to synthesize its answer from the provided sources instead of relying on pre-trained memory. This architecture reduces unsupported outputs, yet it does not entirely solve the problem. Models are still prone to hallucination, and they particularly struggle with preserving numeric details such as dates and percentages [3], [4].

To address these issues, GraphRAG enhances this pipeline by introducing a knowledge graph [5]. Instead of treating the corpus as a disorganized pool of text chunks, it maps an explicit structure over entities and their relations and expands retrieval along those pathways. The primary benefits are achieving better entity resolution and enabling true multi-hop reasoning. The current literature explores several routes to reach these goals, ranging from community-driven summaries over induced graphs [5] to applying neural retrieval over graph structure [6] and memory-inspired indexing [7]. We treat the advantages of graph expansion as a variable that must be rigorously measured, rather than a baseline assumption.

Both lines of work optimize the quality of the final answer. High-stakes deployments also need an audit trail: months later, an auditor may ask which sources were consulted, which configuration was used, and whether the records are unaltered. A conventional RAG system answers the first at best with citations it may have fabricated, and cannot answer the other two.

This is a security problem before it is a natural-language problem. To support after-the-fact audits, the system needs to provide cryptographic evidence that binds the served answer to the exact set of documents retrieved. This record must be impossible to modify without triggering immediate detection, and it must allow a third party to verify the interaction without trusting the system operator. Certificate Transparency established these cryptographic properties for the web certificate ecosystem, and is inspiring for model inference.

It is worth separating this goal from a related one with which it is often conflated. Proving that an LLM executed its computation accurately is entirely different from proving what specific context it was fed. A proof of correct computation over fabricated context remains a valid proof. Zero-knowledge systems for inference [8] establish the former. What an auditor needs is the latter—proof that the evidence on record matches the evidence the system actually retrieved at the time it claims. These two approaches complement each other; this paper focuses on building and evaluating the second.

We outline a GraphRAG system designed to provide exactly this level of verifiability. For every answer the system serves, it generates a Verifiable Inference Receipt (VIR): a canonically serialized, cryptographically signed manifest. It binds the user’s question with the retrieved evidence, the graph state traversed, the claims extracted by the model, and the decision of our versioned policy layer. The latter policy layer (Candor) gates each answer as *allow*, *qualify*, or *abstain*, ensuring that an answer the retrieved evidence does not support is withheld or explicitly qualified. Moreover, generated receipts are appended to an append-only Merkle transparency log, ensuring the record can be checked long after the serving system is gone.

In this paper, we introduce two primary contributions: Candor, a versioned policy decision component, and an integrated receipt system for GraphRAG. Together, they allow any third party to independently verify a question-answer pair using only a public key. Our layer-isolated evaluation methodology measures what each architectural layer—receipt, policy, and graph—independently costs and adds.

[*] Corresponding author.

Because the regulatory domain demands strict auditability, we evaluate our proposal on six public regulatory corpora across the EU, UK, and US (GDPR, EU AI Act, NIS2, UK GDPR, HIPAA, and CCPA/CPRA). Nothing in our proposal is specific to this context: because the mechanism binds evidence identifiers, a policy decision, and an answer hash, it can be attached unchanged to any deterministic RAG pipeline.

## II. Related Work

Proof-Carrying Answers (PCA) attach cryptographic evidence to RAG outputs [9], focusing on pre-release corpus authenticity against data poisoning, whereas our architecture targets post-hoc accountability for historical behavior. Because of these differing goals, PCA binds only the data needed to admit a single claim. In contrast, our receipts capture the traversed graph state, versioned policy configurations, and log inclusion proofs to ensure long-term auditability. The two approaches are complementary; an ideal deployment concerned with both would pair authenticated retrieval with a logged and receipted inference system. Section IV-D measures a signed-citation analogue against our receipts.

Zero-knowledge systems successfully prove that an LLM executed a specific mathematical computation accurately and that it was executed faithfully on a committed model and input [8]. While this offers a rigorous cryptographic guarantee of the execution, such a proof says nothing about whether the input was authentic or actually retrieved from claimed evidence. Broader frameworks do target AI provenance [10] but are not instantiated against a working retrieval system with a measured cost, which is the gap this paper addresses.

Our design builds on append-only Merkle logs which offer tamper-evident records without requiring absolute trust in a single central operator [11]. Our contribution is not the log structure itself, but defining the inference manifest leaves required for a record to remain meaningful once the system that produced it is gone.

Standard algorithmic auditing frameworks [12] and risk-management guidance [13] define what a deployed AI audit trail should look like, treating it as a core organizational commitment. Unfortunately, they do not specify how to make these trails tamper-evident or mechanically accessible for outside verification. Our receipt design acts as a tangible, cryptographic solution that naturally composes with these existing frameworks.

Current work in this domain [14] spans compliance-oriented pipelines [15] and retrieval benchmarks over legal corpora [16], and evaluation frameworks for retrieval-augmented systems more generally [17] supply the quality metrics such work reports. Yet, these studies focus strictly on the quality of the final generated answer. To our knowledge, no existing work measures whether a legal answer’s provenance can be checked independently after the fact—the exact capability a regulator or court demands.

## III. System Design

Figure 1 shows the life cycle of a request. The query navigates through retrieval, optional graph expansion, answer composition, claim normalization, a policy decision, and finally receipt generation. All intermediate states are securely persisted alongside the final served answer.

We ingest source documents using a canonical pipeline. Raw text is segmented into provisions, defined terms are extracted, and citation edges between provisions are resolved. The resulting data is then projected into two separate structures: a chunk store and a property graph. The graph carries three node types—law documents, provisions, and defined terms—which are interconnected by containment, citation, term-mention, and term-definition edges. Every node carries a deterministic domain-derived key rather than a fragile database-internal identifier, keeping receipt graph references resolvable across database re-ingestions.

We utilized PostgreSQL with a vector index for the chunk store to support full-text search, dense vector similarity, and a hybrid fusion of the two methods. In its canonical configuration, the service retrieves the top five chunks by their hybrid score. Ranking is then made total by breaking score ties on chunk identifier. Without a total order, two runs of the same query could return identical evidence in different sequences, generating different manifests and receipts for the same work.

When this feature is enabled, the provisions from the seed chunks are expanded by a bounded one-hop subgraph expansion. The traversal is not restricted by edge type: it follows every relationship incident to the seed provisions, including citation, term-mention, term-definition, and document-containment edges. Depth is a configurable parameter; we fixed it at one hop based on ablation studies detailed in Section IV. Every node and edge visited is recorded, because they are part of what the answer was derived from, and thus must be attested in the final receipt.

The system composes the answers either extractively—by selecting sentences from retrieved chunks—or by a hosted LLM prompted with the retrieved context. Regardless of the method, we decompose the composed answer into individual claims. Each claim’s subject and object are bound to graph keys where they can be resolved. This binding is what later permits a claim to be re-checked against the graph, extending verification beyond the isolated text chunk it cited.

Retrieval determinism is a precondition for the design. A receipt can serve as a meaningful record of what the system retrieved only if identical queries retrieve identically. This ties the mechanism to the reproducibility literature [18], as a signed manifest takes its meaning from pipeline determinism; generation variance is addressed in Section IV.

### *A. Verifiable Inference Receipts*

For every answer, the system produces a manifest carrying the specific run identifier and creation time, alongside the question and retrieval parameters (such as mode and expansion depth), the byte length and digest of the answer, and retrieved chunks. Each chunk record contains its chunk, document, and provision identifiers, retrieval score, and a digest of its text. The manifest also logs the traversed graph nodes and edges, the extracted claims with their entity bindings and cited chunks, and the policy decision. This policy decision is accompanied by the identifier and digest of the control set that generated it.

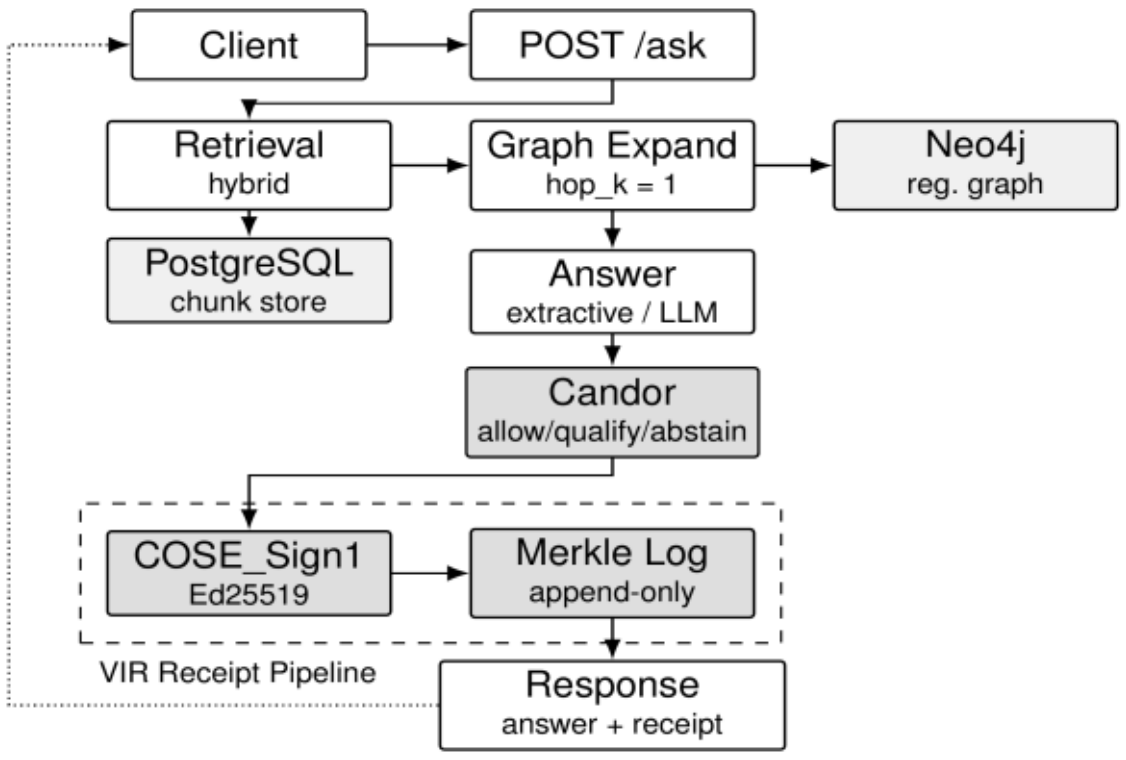

Fig. 1. System architecture. Shaded components form the verifiability layer: the policy engine and the receipt pipeline.

Two design choices in this manifest carry most weight. First, storing chunk-text digests rather than raw text keeps receipts compact without duplicating the corpus, while detecting any later modification of a cited chunk. Second, storing the policy version’s digest ensures the exact rule set governing a historical answer is permanently bound to the record. An auditor can retrieve those rules and re-evaluate the decision, independent of future policy shifts.

To ensure consistency, the serialization process is strictly deterministic. We sort all object keys, enforce a single permitted representation for numbers, and apply documented orderings to the manifest’s array fields. For example, chunks are sorted by descending score and then identifier; graph nodes are sorted by key, and edges are sorted by type and endpoints. Only after the canonicalization step is the byte string digitally signed. This ordering is essential: signing a non-canonical encoding could cause a verifier rebuilding the same logical manifest to compute different bytes and reject a valid receipt.

Once the manifest digest is generated, it is appended as a leaf to an append-only Merkle log. This log supports inclusion proofs—which establish that a given receipt is in the tree at a stated size—and consistency proofs, which establish that a newer tree is an extension of an older one and not a divergent rewrite. Inclusion and consistency proofs grow as $O(\log n)$ in the number of logged receipts $n$, independent of the size of the knowledge graph. A receipt commits digests of the traversed subgraph only, which the hop depth bounds, so its size follows the visited neighborhood rather than the whole graph (ranging from a median of 13.4 KB to 245 KB at the 95th percentile over the 4,110 stored receipts). Checking a receipt’s signature takes a median 133 μs, or 155 μs with its inclusion proof; the full offline audit of Section IV takes 58–62 ms. The log possesses no deletion path whatsoever.

Verification relies on a trustless process. A third party holding the public key can independently rebuild the manifest from the receipt, apply the ordering rules, re-canonicalize the data, and check the signature over the resulting bytes. From there, they can check the inclusion proof against a logged root. None of these verification steps requires the serving system to be online, cooperative, or even honest. Although the operator is still the one producing the root, this architecture guarantees post-hoc verifiability without relying on operator honesty during record creation.

## *B. Candor Policy Layer*

Candor is our deterministic, versioned rule engine stored in the database that evaluates composed responses immediately before signing. Because every run binds the active version identifier and its digest into the manifest, any historical decision can be reproduced against the precise rules that originally produced it.

The engine evaluates five rules in an order (Table I), and the first rule to trigger *abstain* immediately terminates evaluation. Two of these gates are noteworthy. First, the evidence gate abstains when distinct retrieved chunks fall below a threshold, ensuring fluent answers built on insufficient evidence are not served. Second, the temporal gate abstains if the query date precedes GDPR’s entry-into-force date, preventing answers about a legal state that did not yet exist. Additionally, the numeric rule is deliberately blunt: it downgrades any answer containing a bare numeral to a *qualify* status. The reasoning is that unsupported numerical figures are the failure mode with the worst consequences in this domain. Over-abstention, however, comes from the abstain gates, not from this rule (Section IV).

Abstention replaces the generated answer with a fixed refusal string; qualification prepends an explicit caveat. Both outcomes are recorded in the receipt, so a refusal is as auditable as an answer. Unlike a conventional guardrail, which keeps no record of the rule set behind a refusal, Candor lets the decision be re-examined after the rules change.

TABLE I.

CANDOR DECISION RULES, EVALUATED IN PRIORITY ORDER. THE FIRST ABSTAIN TERMINATES EVALUATION.

| # | Rule | Condition | Decision |
|---|---|---|---|
| 0 | empty draft | composed answer is empty | abstain |
| 1 | out of scope | no domain term present in question | abstain |
| 2 | low evidence | unique retrieved chunks < threshold | abstain |
| 3 | temporal gate | query date precedes entry into force | abstain |
| 4 | numeric | numeral outside citation markers | qualify |
| – | (default) | none of the above fired | allow |

## *C. Metrics*

Table II defines the structural metrics used throughout the paper. The evaluation harness computes them without human labeling and deliberately separates them from judged quality scores. The structural metrics measure whether the pipeline’s internal bookkeeping is functioning properly, while the judged quality scores assess whether the final answer is actually good. We note that pf is biased towards extractive output, which reproduces chunk wording verbatim, so we treat true_pf and judged faithfulness scores as our primary faithfulness signals.

## *D. Threat Model*

Cryptographically binding the question, evidence set, answer, and active policy version into the signed manifest prevents retroactive substitution, silent configuration drift, and cross-query receipt replay. It detects log tampering against any root a verifier has previously observed, as a consistency proof fails if the underlying tree has been rewritten.

The system assumes the integrity of the signing key and does not protect against corpus poisoning or an operator deliberately serving fabricated text chunks. The log is operator-maintained, so its guarantees are relative to roots that have been observed outside the operator: an operator with full database control whose roots were never distributed could rebuild the tree and recompute a consistent root.

TABLE II.

STRUCTURAL METRICS. ALL ARE RATES IN [0,1]; ↑ / ↓ MARKS THE PREFERRED DIRECTION.

| Metric | Dir. | Definition |
| --- | --- | --- |
| pf_cite | ↑ | Fraction of claims citing a retrieved chunk. |
| pf | ↑ | Fraction of claims meeting the token-level Jaccard overlap threshold with cited chunks. |
| true_pf | ↑ | Fraction of claims with both ends bound whose subject reaches the object within three hops in the live graph. |
| ELR | ↑ | Entity linkage rate over the 26 questions carrying gold entity annotations. |
| UNR | ↓ | Unsupported numeric rate: numerals in the answer absent from retrieved evidence. |
| TVR | ↑ | Temporal validity rate against the as-of date. |

# IV. EVALUATION

## *A. Setup*

Ingesting the six corpora named in Section I produced 1,878 provisions, 252 defined terms, and 1,159 citation edges. We tested 85 questions across eight ablation cells (toggling the graph, policy, and receipt layers independently) and two answering modes, running this matrix three times for both DeepSeek V4 Pro and Llama 3.3 70B at temperature 0, yielding 4,080 runs per model. For targeted evaluation, we utilized a 15-question numeric reference test set and a vector-only TextRAG baseline. An LLM judge (Qwen2.5-7B-Instruct-Turbo) scored answer quality on a 1–5 scale for faithfulness, correctness, and relevancy; the 718 judged answers were also rescored by two further judges, MiniMax-M3 and Qwen3.5-9B, with the same rubric and score anchors.

TABLE III.

JUDGED ANSWER QUALITY, 1–5 SCALE, WITH BOOTSTRAP 95% CONFIDENCE INTERVALS OVER 1,000 RESAMPLES. TOP: AS-RUN JUDGE (QWEN2.5-7B-INSTRUCT-TURBO); BOTTOM: THE SAME ANSWERS RESCORED BY MINIMAX-M3 (M3) AND QWEN3.5-9B (Q3.5). ALL ROWS INCLUDE THE 126 CANDOR REFUSAL ROWS.

| Model & Judge | n | Faithfulness | Correctness | Relevancy |
| --- | --- | --- | --- | --- |
| DeepSeek V4 Pro | 265 | 4.62 [4.53, 4.71] | 4.35 [4.22, 4.47] | 4.16 [3.98, 4.35] |
| Llama 3.3 70B | 453 | 4.09 [3.95, 4.21] | 3.47 [3.34, 3.60] | 3.15 [3.03, 3.29] |
| DeepSeek & M3 | 265 | 4.64 [4.53, 4.74] | 3.98 [3.81, 4.17] | 4.15 [3.97, 4.34] |
| Llama & M3 | 453 | 4.26 [4.15, 4.35] | 3.27 [3.11, 3.43] | 3.77 [3.63, 3.92] |
| DeepSeek & Q3.5 | 265 | 4.31 [4.16, 4.48] | 4.10 [3.90, 4.31] | 4.33 [4.15, 4.49] |
| Llama & Q3.5 | 453 | 3.58 [3.43, 3.73] | 3.24 [3.06, 3.41] | 4.06 [3.91, 4.22] |

## *B. Answer Quality and Reproducibility*

As Table III reports, faithfulness outscores correctness for both models under all three judges, indicating that residual errors stem from retrieval shortcomings rather than hallucinated generation. Absolute scores depend on the judge, but orderings do not: DeepSeek scores above Llama on every metric under every judge, with or without the refusal rows, whose removal raises correctness and relevancy throughout. Mean pairwise agreement (quadratic-weighted $\kappa$) is 0.78 for relevancy, 0.57 for correctness, and 0.39 for claim-level faithfulness; relevancy agreement is driven by the refusal rows and falls to 0.37 without them. One quirk: the as-run judge never assigns correctness score 3 (MiniMax-M3 does, 20 times), acting more like a coarse three-way verdict, so minor correctness differences should not be over-interpreted.

Retrieval is fully deterministic (1.000 top-5 overlap across repeated queries). While DeepSeek’s hosted generation produced byte-identical text 88.1% of the time, this variance does not compromise verification: a receipt certifies what the system actually serves, not what it might serve on a re-run.

## *C. Layer Isolation*

By evaluating the grid independently, each layer can be isolated with the others held fixed. Table IV reports the effect of enabling each in turn, and Figure 2 shows the receipt column across all structural metrics.

TABLE IV.

EFFECT OF ENABLING EACH LAYER (DEEPSEEK, LLM MODE). RECEIPT Δ AVERAGES R1−R0 OVER THE FOUR GRAPH×POLICY CELLS; POLICY AND GRAPH Δ CONTRAST WITH THE CANONICAL CELL (ALL LAYERS ON). JUDGED METRICS IN [1,5] (AS-RUN JUDGE); STRUCTURAL IN [0,1]. JUDGED RECEIPT Δ 95% CIS: FAITHFULNESS [−0.089, 0.167], CORRECTNESS [−0.201, 0.051], RELEVANCY [−0.343, −0.035].

| Metric | Receipt Δ | Policy Δ | Graph Δ |
| --- | --- | --- | --- |
| ELR | −0.003 | −0.160 | +0.397 |
| true_pf | −0.006 | +0.030 | n/a → 0.695 |
| Abstention rate | 0.000 | +0.388 | 0.000 |
| Judged faithfulness | +0.041 | −0.117 | −0.120 |
| Judged correctness | −0.071 | −0.204 | −0.179 |
| Judged relevancy | −0.184 | −1.302 | −0.094 |
| Time to answer (ms) | −2,363 | +14,543 | +8,462 |

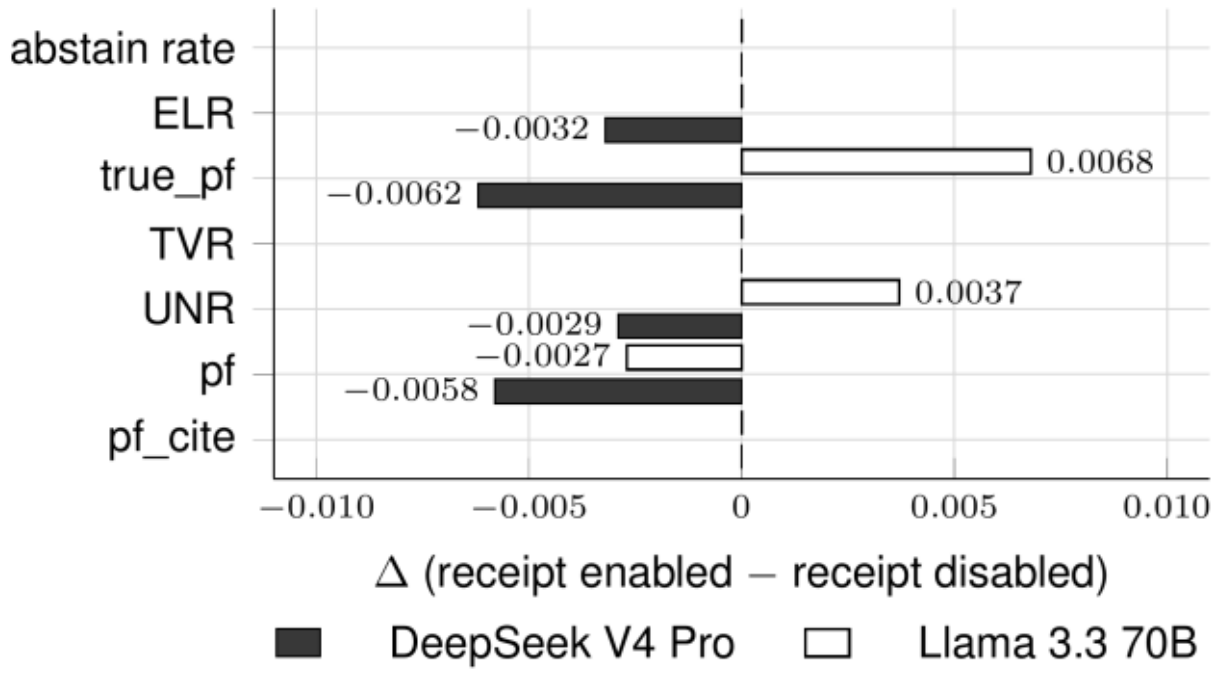

Fig. 2. Effect of enabling receipt generation on the structural metrics of Table II, both models. Every movement is below 0.007 in absolute value, with no consistent direction; unlabeled metrics are unchanged at exactly 0.000. The axis spans ±0.011, whereas the policy and graph layers move the same metrics by up to 0.397 on the identical grid.

The receipt layer is structurally inert. The maximum shift across all structural metrics was just 0.0068, and no metric moves consistently across models: the one that falls for DeepSeek rises for Llama. Receipts are generated after the answer is composed and cannot alter it. On the 69 of 115 receipt-on/off pairs whose DeepSeek answers are byte-identical, the as-run judge’s correctness and relevancy shift is exactly zero; the residual judged shift therefore arises from answers that differ between runs, consistent with run-to-run generation variance (88.1% byte identity), claim-list variation, and judge nondeterminism. Only relevancy’s interval excludes zero (−0.184), and it does not replicate: the two added judges give −0.133 and −0.132 with intervals including zero, and removing the refusal rows shrinks the shift to −0.098 (as-run) and about zero under the added judges (+0.003, +0.013). Receipt verification succeeds on every receipt expected to run, and offline audit averages 58–62 ms.

Candor trades coverage for caution. The policy layer costs 1.30 points of judged relevancy while faithfulness drops by 0.12; the second model shows the same pattern (−0.92). The system does not become less truthful; it becomes less forthcoming: 38.8% of answers are replaced by refusals, and these refusals are the whole relevancy cost; the penalty holds under all three judges (−1.30 to −1.64) and vanishes once refusal rows are removed (−0.100 to +0.025). Entity linkage falls mechanically, since abstained answers contain no entities to link.

The graph expansion buys verifiability, not quality. Activating the graph layer jumps entity linkage from 0.000 to 0.397 and enables graph-verified faithfulness (scoring 0.695). However, it does not meaningfully improve the judged quality of the answers. Given the judge’s coarse behavior, we do not read a 0.18 correctness difference as degradation; rather, under all three judges, the graph produces no judged-quality gain, instead making answers *checkable* in a way flat retrieval cannot achieve. For an audit-focused system, that is the property being bought. Deeper expansion does not help either: entity linkage rises modestly with depth ($0.544 \rightarrow 0.649$) while graph-verified faithfulness collapses ($0.677 \rightarrow 0.122$) across one to three hops, as wider neighborhoods admit topically adjacent provisions that are not evidentially supporting. Single-hop expansion is used throughout.

## *D. Comparison, Forgery Resistance, and Failure Modes*

Against the vector-only baseline, our system’s entity linkage rose from 0.000 to 0.397, a paired difference significant at $p = 0.001474$ with a large effect ($d = 1.26$) and identical to three decimals across both models. The baseline has no abstention mechanism, so it emits an answer for every question regardless of evidence; the full system declines on 38.8%. That comparison varies across more dimensions than the three architectural layers: the baseline answers extractively and relies on dense vector retrieval. Consequently, the latency gap (157 ms versus 54.3 s) largely stems from omitting the generation call, making the isolated ablation results above the primary basis for a causal interpretation.

To evaluate security, we ran twelve offline test suites against the receipt verifier, nine of them adversarial: foreign-key signing, signature stripping, payload byte mutation, manifest tampering with re-canonicalization, chunk-ID injection, corrupted inclusion and consistency proofs, replay under an altered run identifier, and signature algorithm substitution. The verifier rejected all nine, plus four cases added for the comparison below: answer-hash tampering, graph substitution, policy-version swap, and log rollback.

We also compared VIR with a signed-citation baseline modeled on PCA [9]: an Ed25519 signature over the RFC 8785 canonical form of the question, the answer digest, and the retrieved chunk identifiers and digests, with no graph state, claims, policy version, run identifier, or log. It is our constructed analogue, not PCA’s implementation. Over the same 4,110 stored runs, it is about 16× smaller (median 856 B vs. 13,400 B) and verifies in 93 vs. 133 μs, but detects only 6 of the 13 cases VIR detects. It misses replay under another run identifier—the 4,110 runs yield only 395 distinct baseline receipts—graph substitution, policy-version swap, and receipt removal or log rollback, and has no manifest or log to attack in the remaining three.

On our numeric reference test (Table V), the system answered 10 of 15 questions and abstained on 5, including the one deliberately constructed to be unanswerable. Six of the ten answers were exact matches (EM), giving 0.400 [0.198, 0.643] over the full set and 0.600 [0.313, 0.832] over answered questions only (Wilson 95% intervals, identical for both models). While the system struggled on the EU AI Act and NIS2 benchmarks, inspecting the receipts immediately pinpoints why: the governing clause never entered the retrieval context, replacing silent fabrication with diagnosable failure. As a detector of unanswerable questions, Candor (cells with the policy enabled) produced 264 abstentions, 128 of them warranted: precision 0.485, recall 0.615, F1 0.542 (TP 128, FP 136, FN 80, TN 336). The layer therefore catches roughly three in five unanswerable questions but abstains on answerable ones almost as often as it abstains correctly. Pooling all eight cells, including those with Candor disabled, gives a lower bound (recall 0.308, F1 0.377). The dominant error is over-abstention. It comes from the abstain gates (rules 0–3, Table I); the numeric rule only qualifies and never abstains. Calibration should therefore sweep the evidence-gate threshold on held-out questions, replace the GDPR-centered out-of-scope term list with per-corpus terms, and make the numeric rule fire only on numerals absent from the cited evidence.

TABLE V.

Numeric reference test set by corpus (DeepSeek; Llama has the same totals), with the Wilson 95% interval for total EM. No numeric value unsupported by retrieved evidence occurred in any cell of the numeric set (0 of 57 numerals, both models).

| Corpus | n | Correct | Abstained | EM |
| --- | --- | --- | --- | --- |
| GDPR | 3 | 3 | 0 | 1.000 |
| UK GDPR | 2 | 2 | 0 | 1.000 |
| NIS2 | 3 | 1 | 0 | 0.333 |
| EU AI Act | 2 | 0 | 0 | 0.000 |
| HIPAA | 3 | 0 | 3 | 0.000 |
| CCPA | 2 | 0 | 2 | 0.000 |
| Total | 15 | 6 | 5 | 0.400 [0.198, 0.643] |

## V. Limitations

We acknowledge that the numeric test set is a small targeted probe (its EM interval is wider than 0.4) drawn from the ingested corpora, and coverage is uneven across jurisdictions. Another class of limitations is related to our judges: the answer quality is scored by three LLM judges, one of which is a small language model (Qwen3.5-9B, whose scores cluster at 1 and 5); absolute scores depend on the judge (nonetheless, the orderings will hold); judges occasionally score byte-identical prompts differently even at temperature 0; and human validation remains future work. To be fair, the signed-citation baseline is our constructed analogue of PCA, and is not its exact implementation. The 0.007 figure is an experimental upper bound on perturbation across our evaluations; a formal argument may prove the actual bound. The forgery evaluation is a verifier test suite establishing that the specified checks reject the attacks they were designed to catch. Because the transparency log is operator-maintained, its tamper-evidence holds only relative to roots observed externally, as detailed in Section III-D. Retrieval determinism does not provide adversarial robustness, and corpus provenance remains out of scope: a receipt faithfully records that poisoned evidence was used, but cannot detect the poisoning itself.

## VI. Conclusion

We presented a GraphRAG system in which every served answer carries a digitally signed and logged Verifiable Inference Receipt, gated by a versioned policy layer and verifiable by any third party holding only a public key. Isolating each architectural layer shows that they optimize distinct dimensions: receipts remain structurally inert to output quality, the policy layer trades judged relevancy to enforce refusal on evidence-poor queries, and the graph layer provides entity linkage and graph-verifiable claims without directly boosting judged quality—reframing what a knowledge graph is for in this setting. Where the system fails, it fails visibly, and the policy layer abstains instead of fabricating when evidence is absent. In the future, we plan to improve our evaluations with a human questionnaire, calibrate Candor’s gates to improve the abstain rate, and bind log roots to an external time-stamping authority.